\documentclass{aastex701}
\newcommand{\NinputRows}{169{,}403}%
\newcommand{\Nunique}{102{,}313}%
\newcommand{\Nplausible}{88{,}042}%
\newcommand{\Nlong}{1{,}845}%
\newcommand{\NlongKept}{50}%
\newcommand{\Ncensus}{89{,}887}%
\newcommand{\NonTarget}{59{,}172}%
\newcommand{\PurOnTarget}{99.4}%
\newcommand{\NonTargetNew}{12{,}809}%
\newcommand{\NonTargetKnown}{46{,}363}%
\newcommand{\PurNew}{99.0}%
\newcommand{\PrsaInInput}{35.4}%
\newcommand{\PrsaRecovered}{30.4}%

\usepackage{amsmath}

\shorttitle{TESS FFI Eclipsing Binaries}
\shortauthors{Pawar et al.}
\journalinfo{Submitted to ApJS on December 21, 2026}
\usepackage{etoolbox}
\makeatletter
\patchcmd{\frontmatter@title@above}{{\footnotesize Typeset using \LaTeX\ {\bf default} style in AASTeX7.0.1}}{}{}{}
\makeatother

\begin{document}

\title{TESS Eclipsing Binary Stars. II. 50,000+ Eclipsing Binaries in Full-Frame Images from Sectors 1--26}

\author[orcid=0000-0002-0004-0569]{Tilak Pawar}
\email[show]{tpawar@villanova.edu}
\affiliation{Villanova University, Dept. of Astrophysics and Planetary Sciences, Villanova, PA 19085}

\author[orcid=0000-0002-3051-274X]{Marcin Wrona}
\email{mwrona@villanova.edu}
\affiliation{Villanova University, Dept. of Astrophysics and Planetary Sciences, Villanova, PA 19085}

\author[orcid=0000-0001-9786-1031]{Veselin B. Kostov}
\email{veselin.b.kostov@nasa.gov}
\affiliation{NASA Goddard Space Flight Center, Greenbelt, MD 20771}
\affiliation{SETI Institute, Mountain View, CA 94043}


\author[orcid=0000-0003-1309-2904]{Elisa V. Quintana}
\email{elisa.quintana@nasa.gov}
\affiliation{NASA Goddard Space Flight Center, Greenbelt, MD 20771}

\author[orcid=0000-0002-1913-0281]{Andrej Pr\v{s}a}
\email{aprsa@villanova.edu}
\affiliation{Villanova University, Dept. of Astrophysics and Planetary Sciences, Villanova, PA 19085}

\correspondingauthor{Tilak Pawar}

\begin{abstract}
We present a catalog of eclipsing binaries detected in the full-frame images (FFIs) of Sectors 1--26 of the
Transiting Exoplanet Survey Satellite (TESS). Candidates from a quasi-periodic eclipse search of FFI light curves to
a TESS magnitude $T\sim15$ were triaged and vetted, and we determine ephemerides for those with periods up to
13\,days. For each object we estimate the probability that its eclipse comes from the named star using pixel level tests, with a probability below 1\% or above 99\% for nearly 90\% of objects. The eclipse is more likely than not on the named star for more than 50,000 objects, 12,400 of them new as EBs. We
provide eclipse parameters, heuristic errors calibrated on injected binaries and a morphology score, and describe the statistical properties of the catalog, its completeness, and its agreement with earlier catalogs. The catalog accompanies this paper, and the light curves and pixel products will be made available as a MAST High-Level Science Product and on the Villanova TESS EB website,
\url{https://tessEBs.villanova.edu} and 
\url{https://ffi.tessEBs.villanova.edu}.
\end{abstract}



\section{Introduction} \label{sec:intro}

Eclipsing binaries (EBs) are the most direct source of fundamental stellar parameters. Combined with radial
velocities, the light curve of a detached, double-lined EB yields masses and radii that rely on Kepler's laws
and geometry, with a precision of 1--3\% for the best systems
\citep{Andersen1991,Torres2010,Southworth2015}. Such systems test stellar evolution models, including convective
core overshooting and the radius inflation of low-mass stars \citep{ClaretTorres2016,Torres2013,Kraus2011}, and
they anchor the extragalactic distance scale \citep{Pietrzynski2019}. Statistical samples of EBs extending to the
shortest periods can measure the tidal circularization of close orbits \citep{Zahn1977,Meibom2005,Mazeh2008} and
reveal third bodies through eclipse timing \citep{Rappaport2013,Conroy2014,Borkovits2016}. Stellar companions are
common, from $\sim$20--30\% of M dwarfs \citep{2019AJ....157..216W,2025A&A...693A.228C} to $\sim$46\% of solar-type
stars \citep{2010ApJS..190....1R,2014AJ....147...87T} and more than 90\% of B- and O-type stars
\citep{2017ApJS..230...15M,2023ASPC..534..275O}. Thus, a
well-characterized EB sample matters for stellar populations as much as for individual stars.

Many EB catalogs have been compiled over the past two decades (Table~\ref{tab:knowncats}). The Kepler mission
produced a catalog of 2,878 EBs in its field, built over several releases \citep{Kirk2016,Prsa2011,Slawson2011}, and
the TESS 2\,minute cadence data of Sectors 1--26 yielded 4,584 EBs \citep{Prsa2022}. In the TESS full-frame images (FFIs),
a machine-learning search vetted by citizen scientists yielded the 10,001 vetted EBs of the TESS Ten Thousand Catalog and about 900,000 unvetted
EB candidates \citep{Kostov2025}. Searches of TESS data for O- to F-type EBs found 3,155 systems among OBA stars
\citep{IJspeert2021} and 69,058 candidates among OBAF stars, of which 14,573 were characterized \citep{IJspeert2024}.
Gaia DR3 lists about 2.2 million EB candidates from sparse photometry \citep{Mowlavi2023}. Ground-based surveys have
contributed as well, among them ASAS-SN and its value-added catalog \citep{Shappee2014,Jayasinghe2018,Rowan2022}, ZTF
\citep{Bellm2019,Chen2020}, ATLAS \citep{Tonry2018,Heinze2018}, Catalina \citep{Drake2014} and OGLE
\citep{Soszynski2016}, and many of their EBs are aggregated by the International Variable Star Index
\citep[VSX;][]{Watson2006}.

\begin{deluxetable*}{llrlrr}
\tabletypesize{\scriptsize}
\tablecaption{EB catalogs that overlap this work. \label{tab:knowncats} \label{tab:predecessors} \label{tab:litagree}}
\tablehead{\colhead{Catalog} & \colhead{Reference} & \colhead{$N_{\rm EB}$} & \colhead{Localization} &
\colhead{Matched} & \colhead{Same period}}
\startdata
VSX                        & \citet{Watson2006}                 & $\sim$2.6$\times10^6$ & \nodata               & 32,812 & 72.3\% \\
Gaia DR3 EBs               & \citet{Mowlavi2023}                & $\sim$2.2$\times10^6$ & Gaia resolution      & 30,483 & \nodata \\
ASAS-SN EBs                & \citet{Rowan2022}                  & 35,576               & \nodata               & 12,195 & 96.2\% \\
OGLE                       & \citet{Soszynski2026},            & $\sim$1.35$\times10^6$ & \nodata               &  10,303 & \nodata \\
                           & \citet{Glowacki2024}              &                      &                       &         &         \\
TESS OBAF EB candidates    & \citet{IJspeert2024}               & 69,058               & duplicate grouping    &  9,016 & \nodata \\
TESS Ten Thousand          & \citet{Kostov2025}                 & 10,001               & photocenter test      &  7,130 & 82.6\% \\
ATLAS                      & \citet{Heinze2018}                 & 111,674              & \nodata               &  6,539 & 45.6\% \\
ZTF                        & \citet{Chen2020}                   & 419,650              & \nodata               &  4,134 & 96.0\% \\
GCVS                       & \citet{Samus2017}                  & 13,035               & \nodata               &  2,129 & 90.2\% \\
Eclipsing variables        & \citet{Avvakumova2013}             & 7,179                & \nodata               &  1,561 & 86.7\% \\
ASAS                       & \citet{Pojmanski2002}              & 11,099               & \nodata               &  1,272 & 89.2\% \\
TESS 2\,minute EBs         & \citet{Prsa2022}                   & 4,584                & centroid modeling     &  1,183 & 93.3\% \\
TESS OBA EBs               & \citet{IJspeert2021}               & 3,155                & \nodata               &    702 & 86.8\% \\
Catalina                   & \citet{Drake2014}                  & 35,945               & \nodata               &    641 & 87.5\% \\
Kepler EBs                 & \citet{Kirk2016}                   & 2,878                & pixel centroids       &    344 & 98.1\% \\
SuperWASP                  & \citet{Schanche2019}               & 714                  & \nodata               &    212 & 56.2\% \\
TrES                       & \citet{Devor2008}                  & 773                  & \nodata               &    173 & 84.3\% \\
CoRoT                      & \citet{Deleuil2018}                & 2,269                & \nodata               &    163 & 94.4\% \\
LINEAR                     & \citet{Palaversa2013}              & 2,742                & \nodata               &     69 & 92.1\% \\
DEBCat                     & \citet{Southworth2015}             & 195                  & \nodata               &     47 & 97.8\% \\
EROS-2                     & \citet{Kim2014}                    & 53,953               & \nodata               &     18 & 0.0\% \\
\hline
This work                  &                                    & \NonTarget           & probability           & \nodata & \nodata \\
\enddata
\tablecomments{$N_{\rm EB}$ is the number of EB-class entries in each catalog, and the source localization is given
for the catalogs from space photometry. For the OBAF candidates $N_{\rm EB}$ counts all candidates. Matched counts our target-favored
objects with an EB-class entry of the catalog within 10\arcsec\ or by TIC. Most objects appear in several catalogs, so the
column sums to more than the total. Together the catalogs match 46,212 of the \NonTargetKnown\ previously cataloged
target-favored objects, and the other 151 are known through a cataloged family member. Same period is the share of the
target-favored pairs with $P_{\rm ours}/P_{\rm lit}$ within 1\% of 1, leaving out pairs whose period was set to the
cataloged one in review.}
\end{deluxetable*}

The TESS FFIs \citep{Ricker2015} make a near all-sky, homogeneous EB census possible. They cover each
$24^\circ\times96^\circ$ sector for about 27\,days, at a cadence of 1800\,s in Sectors 1--26, 600\,s in Sectors 27--55
and 200\,s from Sector 56, and they reach eclipses on stars to a TESS magnitude $T\sim15$. This coverage comes with
coarse pixels, 21\arcsec\ across, so a photometric aperture of a few pixels frequently collects the light of
several stars, and a neighbor's eclipse can appear in the target's light curve. Previous studies have dealt with
contamination from neighboring stars through centroid offsets and difference images in Kepler, K2 and TESS data
validation \citep{Bryson2013,Twicken2018,Kostov2019,Jenkins2016}, and with some methods that name the most likely source
of a signal \citep{Giacalone2021,Higgins2023}.

We present a catalog of EBs from Sectors 1--26, many of which appear in no earlier EB catalog. Its candidates come from the
FFI search that followed the 2\,minute catalog of \citet{Prsa2022}. We compute the
probability that the eclipse is on the named star, and we also
measure the separation below which the source of an eclipse can no longer be reliably identified, about 6\arcsec.
Sections~\ref{sec:detection} and \ref{sec:ephemerides} describe the eclipse search, the vetting,
the periods and the epochs, and Section~\ref{sec:loc} presents the localization of each eclipse and its validation.
Section~\ref{sec:fitting} discusses the eclipse fits, Section~\ref{sec:catalog} the catalog, its
morphology scale and how to choose a sample, Section~\ref{sec:discussion} its statistical properties and completeness, and
Section~\ref{sec:valueadded} the value-added products.

\section{Detection} \label{sec:detection} \label{sec:data}

\label{sec:ffisearch} \label{sec:qats} \label{sec:sectors} \label{sec:lcsummary} \label{sec:photometry}

The input candidates were found using the quasi-periodic automated transit search \citep[QATS;][]{CarterAgol2013}, in the
form generalized to planets and eclipsing binaries by \citet{Kruse2019}. It was then run on the FFI light curves of Sectors 1--26 \citep{Kruse2021}. QATS finds a sequence of dips without requiring a strictly constant period. The search disfavors contact binaries, because it rejects signals that a sinusoid fits better or that last too long.

\begin{figure*}[t]
\centering
\includegraphics[width=0.85\textwidth]{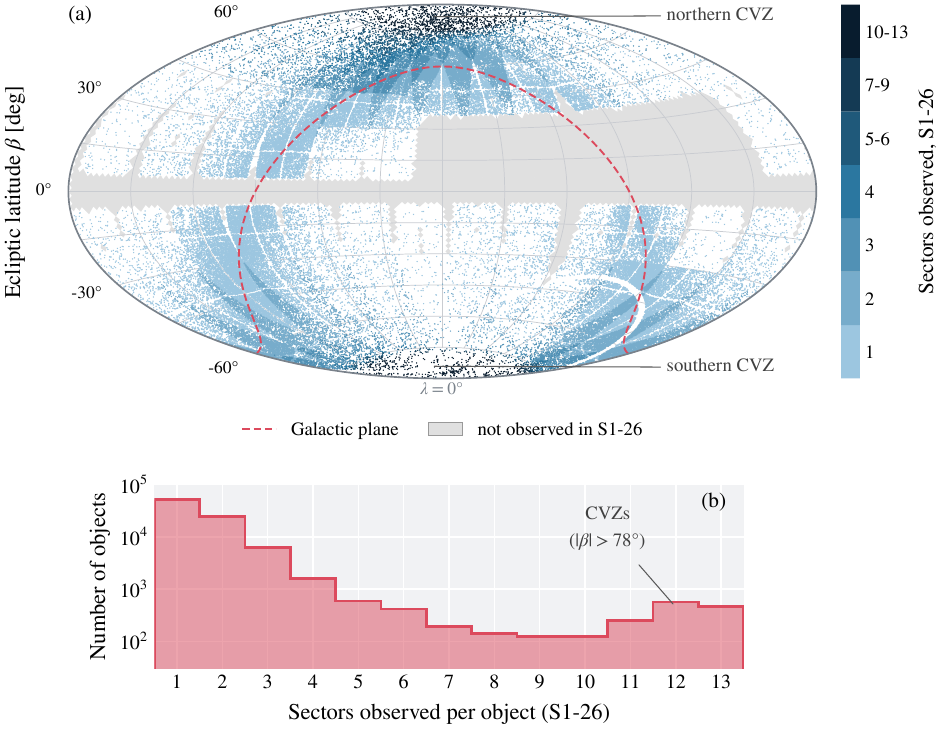}
\caption{TESS coverage of the catalog in the searched Sectors 1--26. (a) Each object with a position, in ecliptic
coordinates, colored by the number of Sectors 1--26 in which it was observed. Gray marks sky that these sectors did not
observe, and the dashed line is the Galactic plane. (b) The distribution of that number.
\label{fig:coverage}}
\end{figure*}

TESS observes each sector over two spacecraft orbits of 13.7\,days, in a 600--1000\,nm bandpass \citep{Ricker2015}. Figure~\ref{fig:coverage} shows how often it observed the catalog objects in Sectors 1--26. Each object's light curve in our sample is aperture photometry of one sector, measured in a fixed $3\times3$ pixel box at the center of a $31\times31$ pixel TESScut cutout \citep{Brasseur2019} centered on the target's position in the TESS Input Catalog (TIC; \citealt{Stassun2019}). We follow the approach of \texttt{eleanor} \citep{Feinstein2019} and estimate the sky over the whole cutout. We keep this simple box because weighting the extraction by the point-spread function raised the signal-to-noise ratio by at most about 10\%.

\label{sec:search} \label{sec:longp}A single sector holds two eclipses of one kind only for periods below about 13.7\,days, and its gaps
make even that uncertain, so it cannot confirm a period above $\sim$13\,days. Objects with such a period (\Nlong) stay in the
catalog with a flag and are left out of every count and plot of this paper. Eclipse timing across several later sectors confirms \NlongKept\ of them.

\subsection{Initial vetting} \label{sec:vetting} \label{sec:fp} \label{sec:systematics} \label{sec:planets}

In 21\arcsec\ pixels the dominant impostor is a blend, that is, an eclipse on another target, and we treat it with a blending probability for each target (Section~\ref{sec:loc}). The other impostors are one variable
counted twice, instrumental systematics, transiting planets, and folds at the wrong multiple of the period. At vetting we remove dips at least as deep as the entire flux of the
star, and signals whose largest change is a brightening. Because the same EB can enter a catalog twice, once for each of two neighboring targets, we correlate the light curves of nearby targets that share a period, and a
strong correlation means one variable seen more than once. Strongly correlated pairs are joined into \emph{families}, groups of targets that show the same eclipse (Section~\ref{sec:families}). An eclipse-like drop that appears at the same times in unrelated stars on the same CCD is
instrumental. Our test detected no such signal for the target-favored systems with clean light curves, except at
periods near one TESS orbit (12.6--13.7\,days), where such signals are common. We therefore inspected
by eye the unconfirmed input periods of 12.5--13\,days, and rejected more than half of them. Matched to the TESS Objects of Interest \citep{Guerrero2021} that have a known or confirmed planet at our period, 92 plausible objects turn out to be planets, and the catalog flags them as such.

\label{sec:sets}Our \NinputRows\ input light curves were reduced to \Nunique\ unique objects once the light curves that show the
same eclipse are grouped into families. We consider the \Nplausible\ unique objects that survive vetting and have no period
above 13\,days \emph{plausible}. We call a plausible object
\emph{target-favored} (Section~\ref{sec:loc}) when its eclipse is more likely on the named star than on all other stars together ($p_{\rm blend}<0.5$), and we use the
\NonTarget\ target-favored objects for the population statistics.

\section{Ephemerides} \label{sec:ephemerides} \label{sec:periods}

Each object has a period and an epoch of primary minimum. Both are measured in the sector of origin and, where the data allow, refined over all sectors. A period finder returns half the orbital period when the two eclipses are similar, a
multiple of it when the fold shows several similar dips, and a spurious period when trends or systematics dominate.

\subsection{Period determination} \label{sec:pdet} \label{sec:finder} \label{sec:conditioning} \label{sec:triage}
\label{sec:p2p} \label{sec:provenance} \label{sec:arbiter} \label{sec:parity} \label{sec:boost} \label{sec:indep}
\label{sec:review} \label{sec:passes}

The first period estimate of each input candidate came from a box-least-squares search \citep{Kovacs2002} and from \texttt{ECLIPSR}
\citep{IJspeert2021}. We then clean each light curve of ramps, flares and trends and measure the period again with the phase dispersion statistic of \citet{Stellingwerf1978}, which assumes no eclipse shape. Where this period and the first estimate disagree, a fold test at half, once and twice the period decides between them by the Bayesian information criterion \citep{Schwarz1978}.

\begin{figure*}[t]
\centering
\includegraphics[width=0.92\textwidth]{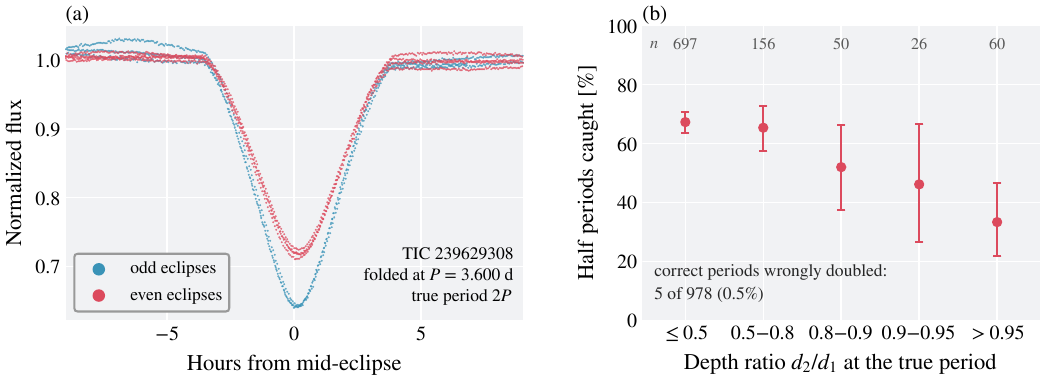}\\[6pt]
\includegraphics[width=0.92\textwidth]{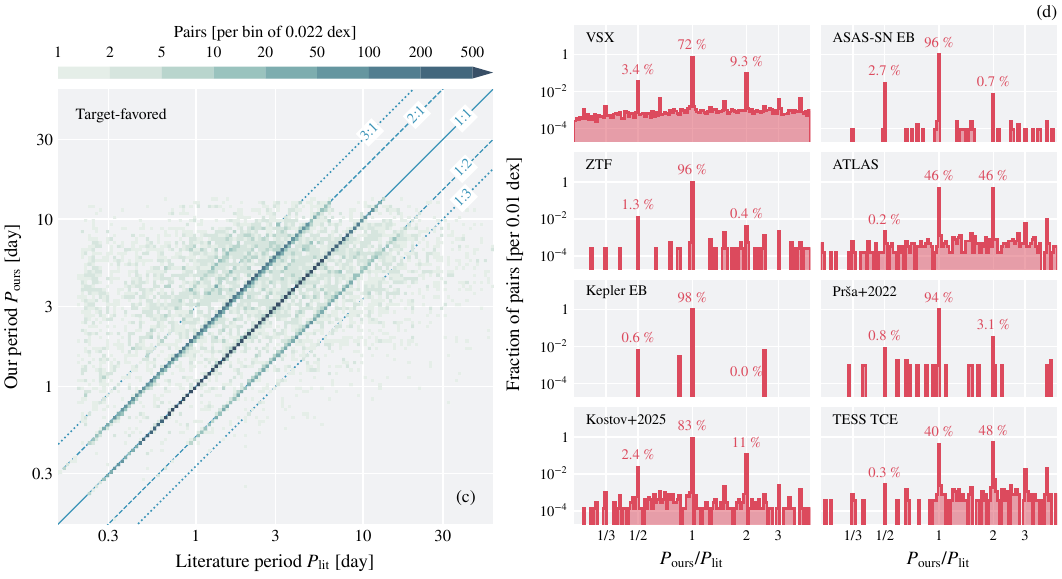}
\caption{Checks of the periods. Top, the 200\,s odd/even test. (a) TIC~239629308 folded at 3.600\,days, with alternate eclipses in two colors. The
even eclipses are shallower, so the true period is twice this. (b) The share of synthetic half periods caught against the
depth ratio of the two eclipses at the true period, with $2\sigma$ intervals. The lower left gives how often correct truth
periods were doubled. Bottom, our periods against literature periods for the previously cataloged target-favored systems, on the
pairs of Table~\ref{tab:knowncats}. (c) All
object--catalog pairs, with the ratios 1, 2, 1/2, 3 and 1/3 marked. (d) The distribution of $P_{\rm ours}/P_{\rm lit}$ for each
catalog, with the shares at 1, 2 and 1/2. \label{fig:arbiter} \label{fig:litperiods}}
\end{figure*}

The periods are then checked against data the search did not use. If the true period is $2P$, alternate eclipses at $P$ are
the primary and the secondary, and their depths differ unless the two stars are alike. Our odd/even test doubles a period when the odd and even depths differ significantly and in the same
sense in every sector, and no secondary eclipse shows at $P$ (Figure~\ref{fig:arbiter}a). On the orbital periods of Gaia DR3 spectroscopic binaries
\citep{2023A&A...674A..34G} and of Kepler EBs \citep{Kirk2016} it doubled only 0.5\% of the correct periods. It catches most half
periods when the secondary is clearly shallower than the primary, but few when the two depths are nearly equal
(Figure~\ref{fig:arbiter}b).

A box search on cleaner light curves of the fainter objects, made from TESS-Gaia Light Curve (TGLC) point-spread-function photometry \citep{Han2023}, confirmed the catalog period for most objects with shallow eclipses or strong trends.
We also inspected the light curves by eye at several stages, covering most of the catalog. For systems with two visible eclipses, 97\% of our periods agree with cataloged periods that did not set ours (Section~\ref{sec:known}).

\subsection{Epochs and accuracy} \label{sec:epochs} \label{sec:eclipsr} \label{sec:ephacc} \label{sec:perr}
\label{sec:aliasrate} \label{sec:extperiods} \label{sec:ephemerr}

Nearly every plausible object has an adopted epoch, measured at the adopted period. It comes from the eclipse times in all sectors where these give the period, and otherwise from the light curve of the sector of origin. We check every epoch against the independent eclipse finder ECLIPSR
\citep{IJspeert2021} and against published epochs. Ours agree with those of \citet{Prsa2022} to about two minutes, and with Kepler epochs \citep{Kirk2016}, once carried more than a decade forward, to about seven minutes.

Our period agrees with 80\% of the Gaia DR3 spectroscopic orbits \citep{2023A&A...674A..34G}, and most of the others are
single-lined orbits at an unrelated period, as expected for a third body in the system \citep{2006A&A...450..681T} or
for an unreliable orbital solution \citep{2022MNRAS.517.3888B}. Where ours is the true period, the eclipses of a 3\,day binary can still be predicted to well within an hour a year
later. Most of our remaining period errors are factors of two, in systems whose two eclipses look alike or where only one is seen.

Every period of a plausible object, and nearly every epoch, has an associated uncertainty. For most objects the period uncertainty comes from the eclipse times across all sectors. More than half of the
periods are good to a few seconds and the others typically to about a minute, while the epochs are good to a few
minutes.

\section{Localizing the Eclipse} \label{sec:loc}

The target light curve originates in the summed light in its $3\times3$ pixel aperture, about
one arcminute across, so an eclipse in it may belong to any star in that aperture. For each object we compute $p_{\rm blend}$, the
probability that the source of the eclipse is not the target, given the pixels and the Gaia DR3 stars \citep{Prusti2016,Vallenari2023} around it.
We define it as
\begin{equation}
p_{\rm blend} \equiv \Pr\left(\text{source}\ne\text{target} \;\middle|\; \text{pixels, Gaia DR3 stars}\right).
\label{eq:pblenddef}
\end{equation}
Its complement, $1-p_{\rm blend}$, is the probability that the source is the named star, or a companion that cannot be discerned from it. A high $p_{\rm blend}$ means that the eclipse most likely comes from a neighbor, still a real EB but a misattributed one, and a low $p_{\rm blend}$ means that it most likely corresponds to the target. Whether the eclipse is real at its period is a separate question, settled by the vetting and the ephemerides. Objects with $p_{\rm blend}\ge0.5$ are \emph{neighbor-favored}.

\begin{figure*}[t]
\centering
\includegraphics[width=\textwidth]{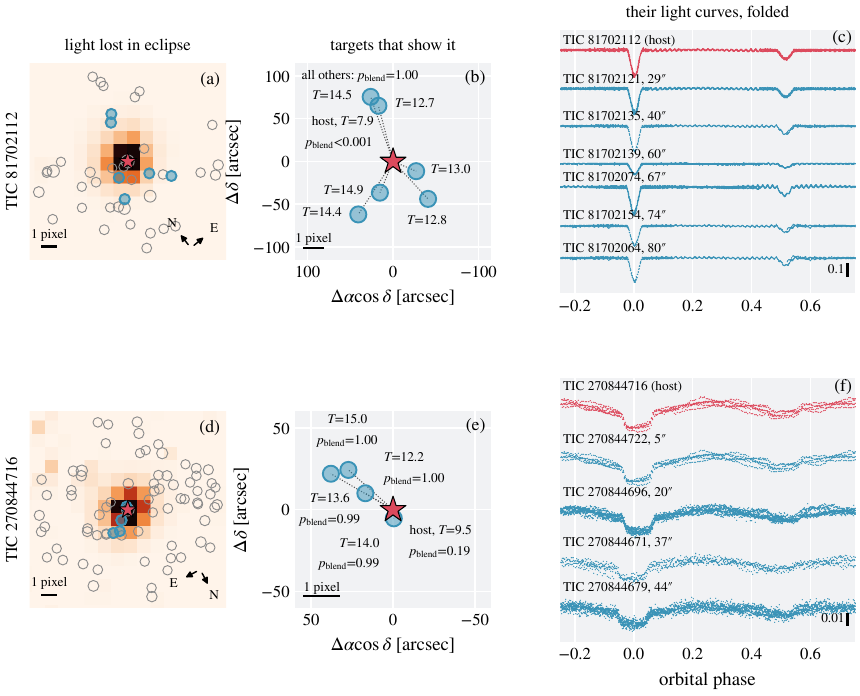}
\caption{Eclipse signal seen in several targets. Each row is one host (star). The top row is the bright TIC~81702112, and the bottom row is TIC~270844716, a less certain host with two family members inside the same pixel. (a, d): The difference image, with Gaia DR3
stars (gray circles) and the other targets that show the same eclipse (blue circles). The light lost in eclipse lies
on the host. (b, e): The positions of these targets relative to the
host, with their $T$ and $p_{\rm blend}$. Family members other than the host are not catalog
rows of their own, but they are scored in the same way, which is how the host is chosen (Section~\ref{sec:families}).
(c, f): Their light curves folded on the host's period, with each primary eclipse at
phase 0, offset for clarity and labeled with the distance from the host. In each row only the host is
target-favored. \label{fig:impostor} \label{fig:family}}
\end{figure*}

Figure~\ref{fig:impostor}a--c demonstrates this problem on one bright system. The 7.7\,day eclipse of TIC~81702112 ($T=7.9$) also
appears in the light curves of six other targets within 80\arcsec, although the light lost in eclipse lies on TIC~81702112 itself.
Brightness alone rules out every faint star around it as the source of its 21\% dip, but it cannot rule out
TIC~81702112 as the source of the dips of its six neighbors, each of which is a candidate EB in our input.

\subsection{\texorpdfstring{Method and validation}{Method and validation}} \label{sec:locbrief} \label{sec:locproblem} \label{sec:combination} \label{sec:prior}
\label{sec:candidates} \label{sec:centroid} \label{sec:pixels} \label{sec:rawscore}

We start by estimating the probability that the eclipse is on a neighbor divided by the probability that it is on the target. The two start
as equally likely, as the pixels decide nearly every object. Two tests on the pixels then move the odds,
\begin{equation}
\frac{p_{\rm blend}}{1-p_{\rm blend}} = F_{\rm cen}\,F_{\rm map},
\label{eq:pblend}
\end{equation}
where each $F$ is the likelihood ratio of one test. It measures how much more probable the test's result is if the eclipse is on a neighbor than if it is on the target, and it falls back to 1 where the test yields no result. Both consider only stars bright enough to feature the
observed dip. We present two pixel-level tests below.

\subsubsection{\texorpdfstring{The centroid and the eclipse map}{The centroid and the eclipse map}} \label{sec:loctests}

The \emph{centroid} shows where in the image the light is lost during eclipse. In each sector with sufficient eclipses we subtract the mean image in eclipse from the mean image out of eclipse and fit this difference image with the mission pixel-response function (PRF; \citealt{Vanderspek2018}). The sectors are then combined into one centroid. The uncertainty is calibrated on binaries where we know the true source of variability from other surveys. The centroid's likelihood ratio compares the target $T$ with the nearby Gaia
stars $j$,
\begin{equation}
F_{\rm cen} = \frac{\sum_{j\ne T} u_j L_j + u_0 L_0}{L_T}, \qquad u_j\propto\left[1+n_j^{1/s}\right]^{-1},
\label{eq:fcen}
\end{equation}
where $L_j$ is the probability of the measured centroid if the light were lost at star $j$. The term $u_0L_0$ allows
for an eclipsing star that Gaia does not list. Its position is unknown, so $L_0$ is the same everywhere in the fitted
image, one over its area. A star that gives a fraction $\varphi_j$ of the aperture's light must dim
by $n_j=d_{\rm obs}/\varphi_j$ to account for the observed depth $d_{\rm obs}$, so the weights, which sum to one, fall steeply
for stars too faint to account for the dip. How steeply depends on how well $n$ is known. For confirmed hosts the host's own
$n$ should be near one, and its measured scatter sets $s$, from about 0.1 for bright targets to about 0.5 for faint
ones. The same terms name the most likely other star. The catalog accepts this new candidate only when $p_{\rm blend}\ge0.5$ and
$F_{\rm cen}>1$, and one star carries at least 95\% of the numerator of Equation~\ref{eq:fcen}. On known blends the
star named this way is correct in more than 99\% of cases. The centroid is often missing at long periods, where a
sector holds too few eclipses to measure its error, and in crowded fields.  For targets brighter than $T=6.8$ the
centroid is not used, because saturation bleed affects it. For about 10\% of the target-favored objects there is
no centroid, and the probability rests on the eclipse map alone.

Like the centroid, the \emph{eclipse map} uses the principle that the light the binary loses is spread over the pixels by
the PRF of the star that loses it. But instead of the mean images in and out of eclipse, it uses every frame, in up to
two sectors. As in TESS-Localize \citep{Higgins2023}, the shape of the eclipse is carried by the harmonics of the orbital frequency, which we take from our period, and we keep the first 20 harmonics that stand clearly above the noise in the light curve of the target's aperture. Fitting each pixel's light curve with these sinusoids gives images of where the light varies, and one PRF fitted to them locates the varying star. Each Gaia star nearby is weighted by how well it agrees with that position, given the scatter of such fits.

Beyond TESS-Localize, we require that the located star account for the depth seen in the aperture and that the eclipse
repeat from cycle to cycle, as the light of another variable star leaking into the harmonics does not. We also fit the
signals of other variable stars in the cutout at the same time, so that they are not taken for the binary.
The eclipse map then points to the target or to a neighbor, or is inconclusive. The formal errors of its fits are
unreliable, so its likelihood ratio comes instead from how often each outcome occurs
(Section~\ref{sec:loclimits}).

Both tests need the correct period, because at a wrong period the frames taken as in eclipse are mostly out of it and
the harmonics miss the eclipse. We scored 10,000 catalog objects again, once at their own period and once at a random
one. Of those with a confident centroid, 92\% gave a centroid again at their own period, but only 15\% at the random one. A quarter of the confident centroids that remained favored the other star, so a wrong period mostly silences the tests rather than misleading them. Our remaining period errors
are mostly a factor of two (Section~\ref{sec:epochs}), which still places the eclipses at fixed phases, and for nine in
ten labeled objects the eclipse map then locates the same star. Where the eclipse is weak, a wrong period can instead make the
eclipse map attribute the eclipse to another variable star.

Because an eclipse is a short dip, a single sinusoid at the orbital frequency holds
only about a tenth of its depth, while about 12 harmonics hold all of it. On the 46 labeled objects without a centroid,
the eclipse map with all its harmonics names the correct star for more than twice as many objects as with the fundamental alone,
and its positions are about six times more precise.

\subsubsection{\texorpdfstring{Validation using known binaries}{Validation using known binaries}} \label{sec:locval}

\begin{figure*}[t]
\centering
\includegraphics[width=0.61\textwidth]{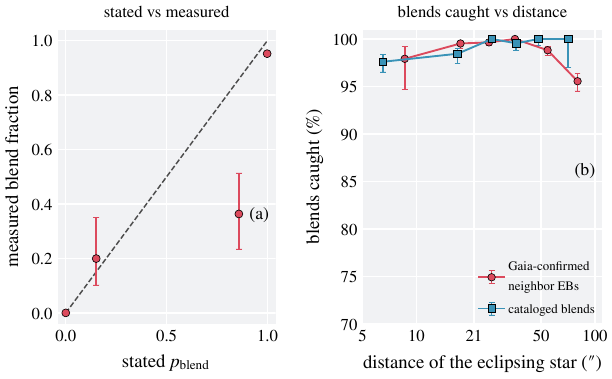}\\[6pt]
\includegraphics[width=0.62\textwidth]{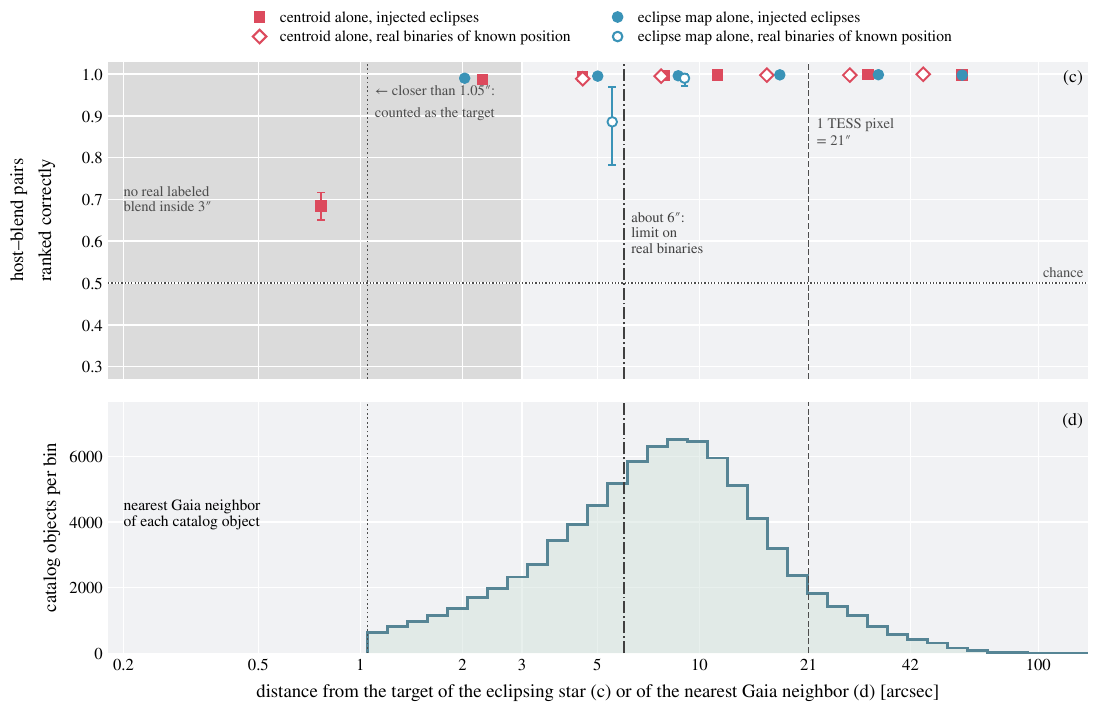}
\caption{Validation and limits. Top, the accuracy of $p_{\rm blend}$ on known stars. (a) The
measured blend fraction against the stated $p_{\rm blend}$ for cataloged EBs, with the dashed line where the two are equal. (b) The share of blends
caught against the distance of the eclipsing star from the target. Bottom, the angular limit. (c) How well the centroid and the eclipse map, each used alone, rank blends above hosts. The ranking is measured as the chance that a blend scores higher than a host (the area under the receiver operating characteristic curve) and is shown for eclipses injected into real TESS pixels and for real
binaries, in separation bins with at least 20 blends. For the eclipse map, the ranking uses the strength of its fit rather than its final answer. The limit of about 6\arcsec\ is dash-dotted. (d) The distance of the nearest Gaia neighbor of every
catalog object, leaving out the target's own Gaia source within 1.05\arcsec. \label{fig:locval} \label{fig:angular}}
\end{figure*}

We test the probability on about 5,000 cataloged hosts and blends. A host label needs two catalogs (neither based
on Gaia or TESS) that confirm an EB at the target, at least one of them at our period. A blend label needs the eclipse to be
cataloged on another star more than 10\arcsec\ away, or 3--10\arcsec\ away for a close blend. Of the 3,726 hosts, 97.8\% are target-favored, and 99.7\% of those without a family. Nearly every blend is caught whatever the distance of its source (Figure~\ref{fig:locval}b). The blend fraction of the labels rises with the stated probability (Figure~\ref{fig:locval}a). The mix of hosts and blends in the labels is set by the catalogs, however, so the labels cannot test the level of the probability. For that we turn to ZTF \citep{Bellm2019,Masci2019}, which resolves the stars inside a TESS pixel. For plausible objects not in any
EB catalog, ZTF finds the eclipse off the target about as often as the probabilities predict. Among the
target-favored ones, however, it finds a few more such cases than expected, so the stated contamination may be
several times too low. We also keep nearly all the photocenter-vetted hosts of \citet{Kostov2025} that we localize,
including those for which we measure no centroid.

\subsubsection{\texorpdfstring{Validation using simulated blends}{Validation using simulated blends}} \label{sec:loclimits}

The cases above include few blends, and almost none without a centroid. We therefore also make our own blends in
real TESS pixels, where the true source is known. To measure the eclipse map, we take about 22,000 catalog objects and remove each object's eclipse
from every pixel of its cutouts, which leaves a quiet target. We then place a copy of the same eclipse on a Gaia neighbor,
chosen with equal probability among those bright enough to feature it. The copy runs at an unrelated period and is scaled to the original depth in the target's aperture. The eclipse map, run
exactly as on the catalog, points to the neighbor in 94\% of these simulated blends,
while it points to a neighbor for under 1\% of the real hosts. These two rates set the eclipse map's likelihood ratio, so
that its answer weighs heavily in $p_{\rm blend}$. On real blends whose source
is named, the eclipse map points to the neighbor 92\% of the time, a little less often than in the simulations.

\emph{Pixel injections} place an eclipse in the real cutouts of quiet targets, either on the target itself or on a neighbor at a known distance, so that the true source is known without any catalog. The centroid does not resolve two stars in one
pixel, but it measures where the light is lost to a small fraction of a pixel. In the injections it tells the target
from a Gaia-listed companion of similar brightness down to a few arcseconds (Figure~\ref{fig:angular}c). On real
binaries it catches nearly every blend whose source is 5\arcsec\ or more away, but misses some closer ones. The
eclipse map, coarser than the centroid, misses about a quarter of the simulated blends within half a pixel, and on
real blends it is unreliable inside about 6\arcsec\ (Figure~\ref{fig:angular}c). We therefore take about 6\arcsec\
as the closest separation at which the source of an eclipse is reliably identified. Many catalog objects have a Gaia
neighbor that close (Figure~\ref{fig:angular}d), but only about one in ten has one bright enough to account for its eclipse.
Within half a pixel the eclipse map provides a weaker evidence than farther out, but we weigh it the same
at every separation, so there the $p_{\rm blend}$ is lower than it should be.

\subsection{\texorpdfstring{The probability across the catalog}{The probability across the catalog}} \label{sec:locuse}

\label{sec:purity}

To the extent that $p_{\rm blend}$ is calibrated,\footnote{The probability is not validated equally everywhere.
Objects with the eclipse map only, and those below a scan signal-to-noise ratio of 50, have few cataloged labels.} its sum over any selection $S$, such as a user's own cut of the catalog, is the expected number of blends
in that selection, and the complement of its mean is the expected fidelity,
\begin{equation}
\langle N_{\rm blend}\rangle_S = \sum_{i\in S} p_{{\rm blend},i}, \qquad
\langle{\rm fidelity}\rangle_S = 1 - \frac{1}{|S|}\sum_{i\in S} p_{{\rm blend},i}.
\label{eq:sump}
\end{equation}
The target-favored set is expected to be very clean. Summed over its roughly 59,000 objects, $p_{\rm blend}$
gives about 349 expected blends (Equation~\ref{eq:sump}), a stated fidelity of \PurOnTarget\%. These blends
concentrate where the evidence is weakest, and most of them lie among the sixth of objects with a weak pixel signal or
the eclipse map alone. The expected contamination is about 0.2\% with a centroid and a strong pixel signal, about 1\% when the signal is
weak, and about 3\% with the eclipse map alone. For most objects the localization is decisive. About 88\% of
plausible objects have $p_{\rm blend}$ below 0.01 or above 0.99, and under 1\% lie between 0.3 and 0.7, where the
source remains uncertain.

\subsubsection{Families and the choice of host} \label{sec:families}

We join two targets into a family when they share a period, or its double or half, and lie within 2.5 pixels of each other, about as far as the light of a typical target spreads into a neighboring aperture. Targets within one pixel share most of their light and are joined whatever
their periods. We split a family again where the folded shapes of its members disagree. A family's entry is placed on one chosen host,
and the other members keep a pointer to it, so a family is one row in the catalog table. A family is \emph{resolved} when one member is clearly the most likely source,
\emph{probable} when its lead is smaller or it has far more eclipsed flux than any other, and \emph{unresolved}
otherwise. In choosing the host, a nearby Gaia DR3 EB whose period matches the family's, or is twice or half of it, outranks the pixel score. Of about 31,000 families, more than half are resolved and about a third remain unresolved. Where the
localization traces the eclipse to a star in another family with the same period, the two families are merged. Where it
traces it to a star that is not a target, that star is named in the catalog as the most likely other star. A bright eclipse can also reach
targets outside the host's family, and these are caught by their own probabilities. In Figure~\ref{fig:family}a--c,
TIC~81702139 and 81702074, which lie 60 and 67\arcsec\ from the host TIC~81702112 ($T=7.9$) but outside its family, show
the same eclipses. They are entries of their own, both at $p_{\rm blend}\sim1$, so the target-favored set holds the
binary once. They lie about 3 pixels away, where the light of so bright a star still reaches. Electronic crosstalk between CCD readout channels could copy an eclipse far outside the cutout, and we have not searched for such copies.

\section{Eclipse Fitting and Heuristic Error Estimates} \label{sec:fitting} \label{sec:geometry}

\begin{figure*}[t]
\centering
\includegraphics[width=0.85\textwidth]{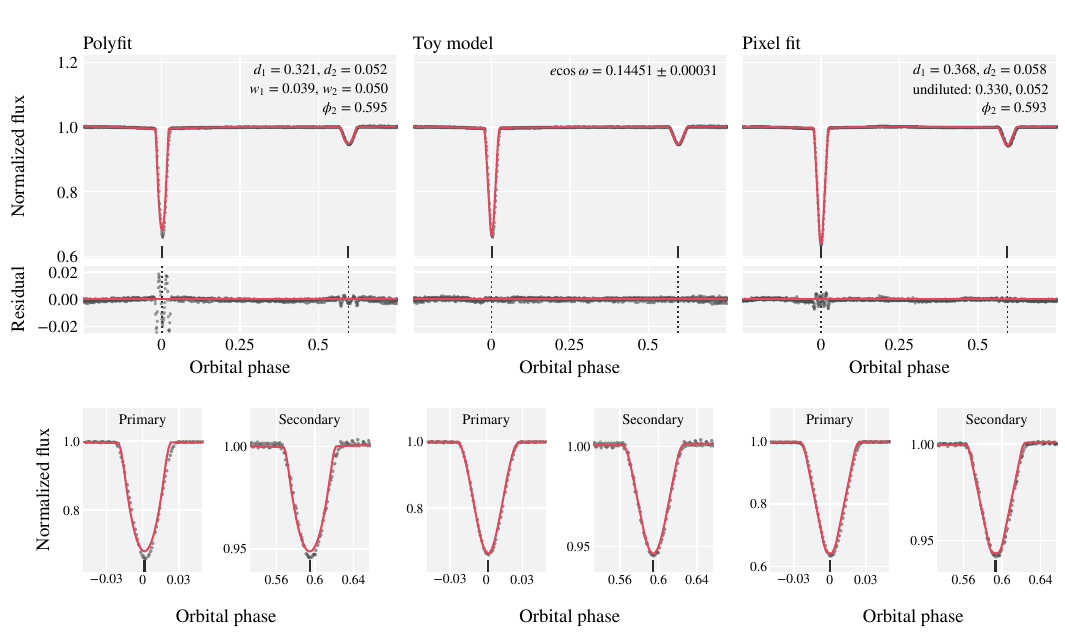}\\[6pt]
\includegraphics[width=0.75\textwidth]{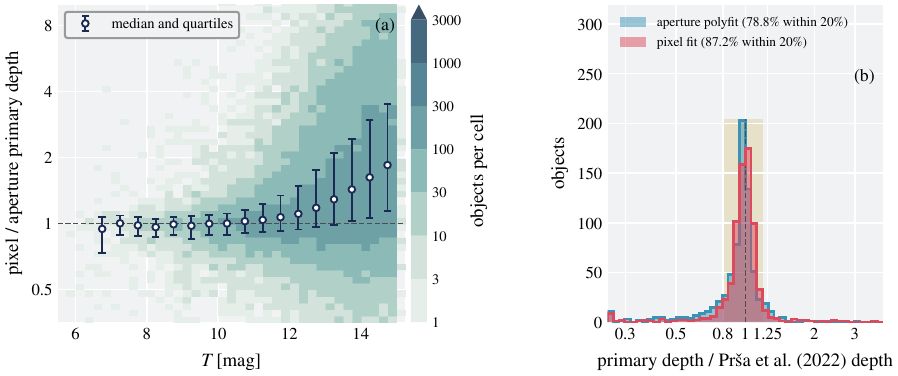}
\caption{Top, the binary TIC~80480402 fitted in three ways, with the polyfit and the toy model on its light curve and the pixel fit on its target-only pixel light curve. Residuals are shown below each fit, and the lower row enlarges
the two eclipses. The $e\cos\omega$ error shown is the formal one. The pixel fit gives the depths of the target-only light curve, and scaling them to the target's own flux, from a fit of the stars in the mean image, gives the undiluted depths. Bottom, the effect of the neighbors' light on the
primary depth. (a) The ratio of the pixel-fit depth (free of that light) to the aperture depth, plotted against $T$ with medians and quartiles. (b) Both depths over the 2\,minute depths of \citet{Prsa2022}, for the objects of Table~\ref{tab:pixprsa}.
The shaded band marks $\pm20\%$. \label{fig:examplefit} \label{fig:dilution}}
\end{figure*}

We fit the eclipses at the adopted period in three ways (Figure~\ref{fig:examplefit}). A polynomial chain fitted to one sector of the folded light curve, which we call the polyfit, assumes no physical model and gives the phase, depth and width of each eclipse and, from its shape, the morphology (Section~\ref{sec:morph}). A toy model of two spheres on a Keplerian orbit, fitted to the same fold, is used only where an orbit is needed, namely for $e\cos\omega$, the secondary eclipse and the test for total eclipses. Both see the eclipses diluted by the neighbors' light, so a fit to the individual pixels of all sectors gives the depths.

\subsection{Light-curve fit} \label{sec:polyfit} \label{sec:ebmodel} \label{sec:adoptedsec} \label{sec:eccclass}

We describe the phase fold with the polynomial chain (polyfit) of \citet{Prsa2008} that estimates for each
eclipse the phase of minimum, the depth and the width, and we call the deeper eclipse the primary. Every system with a
usable fold is also fit with a \emph{toy model} of two limb-darkened spheres on a Keplerian orbit, as in the EBOP code
\citep{NelsonDavis1972,PopperEtzel1981},
\begin{equation}
f(\phi) = c_0\left[L_1F_1(\phi)+L_2F_2(\phi) + a_1\cos2\pi\phi + b_1\sin2\pi\phi + a_2\cos4\pi\phi\right],
\label{eq:ebmodel}
\end{equation}
averaged over each exposure. Here $\phi$ is the orbital phase, $c_0$ the flux level, $L_1$ and $L_2$ the light of the
two stars, with $L_2/L_1=Jk^2$, and $F_{1,2}$ the fraction of each star's light that is not eclipsed at phase $\phi$. The fit
is for the sum of the radii in units of the separation, $r_1+r_2$, their ratio $k=r_2/r_1$, $\cos i$, the
surface-brightness ratio $J$, $e\cos\omega$, $e\sin\omega$, a phase offset and the three sinusoids, which take up the light
between eclipses, such as ellipsoidal variation and irradiation. Limb darkening is quadratic and held fixed at $u_1=0.40$ and
$u_2=0.25$, values typical of the TESS band \citep[cf.][]{Claret2017}, because the FFI light curves cannot constrain it. This toy model's main refinement is $e\cos\omega$, driven by the separation of the two eclipses in phase. Spheres suffice for this, because eclipse timing does not depend on the stars' shapes and few of our systems are near contact (Section~\ref{sec:morph}). The radii and inclination are not measurements, since for most partial eclipses the fit cannot discriminate between $k$ and $1/k$, and the catalog flags these fits. We use them only in the test for total eclipses (Section~\ref{sec:totals}) and release them only as a coarse guide.

The catalog adopts the toy model's secondary eclipse where it is significant, and otherwise the polyfit's, which more readily mistakes noise for a secondary. An object is
classified as eccentric when a secondary is detected and $e\cos\omega$ differs
significantly from zero and agrees with the measured secondary phase. It is classified as circular when the secondary is
detected and a clearly eccentric orbit is excluded. The same holds when the secondary phase $\phi_2$,
measured independently of the model by the pixel fit or the polyfit, excludes such an orbit through $e\cos\omega\approx(\pi/2)(\phi_2-0.5)$,
and otherwise the orbit is left unclassified.

\subsection{Eclipse parameters from individual pixels} \label{sec:pixfit}

The light of every star in the aperture dilutes the eclipses, most notably for faint stars in crowded fields, and differently in each sector. We
therefore also model the individual pixels of every frame as the light of the target, its brighter Gaia DR3 neighbors and a background. Each
star is drawn with the PRF, so that the target's fit amplitude is its light curve without those neighbors' light, and
the light from fainter neighbors is removed by scaling the depths to the target's own flux. We then fit the eclipses of
the pixel-level light curve in all sectors at once. In sector $s$ the model is
\begin{equation}
y_s(\phi) = c_s + \sum_{j=1}^{2}\left(a_{js}\cos2\pi j\phi + b_{js}\sin2\pi j\phi\right)
 - d_{1s}\,E(\phi;\phi_1,T_1,f_1) - d_{2s}\,E(\phi;\phi_2,T_2,f_2),
\label{eq:pixfit}
\end{equation}
where $E$ is a trapezoid, averaged over each exposure, with center $\phi_i$, full duration $T_i$ and flat-bottom
fraction $f_i$. The level, the sinusoids and the depths are fitted per sector while the eclipse shapes are shared, and a
secondary counts as detected at $5\sigma$.

\begin{table}[t]
\centering
\caption{Eclipse parameters from the aperture polyfit and from the pixel fit, against the 2\,minute values of
\citet{Prsa2022} for the 721 objects at the same period for which all three measure both eclipses. The columns give the
share within 20\% (for the secondary phase, within 0.01 in phase) and the gain of the pixel fit in percentage points, with its 95\% bootstrap interval. Widths are first divided by their median ratio to the 2\,minute widths, 1.00 for the polyfit and 1.13 for the pixel
fit. The 2\,minute depths come from SAP light curves, which carry no crowding correction. \label{tab:pixprsa}}
\begin{tabular}{lrrr}
\hline\hline
Quantity & Polyfit & Pixel fit & Gain \\
\hline
Primary depth $d_1$       & 78.8\% & 87.2\% & $+8.5$ ($+5.4$ to $+11.5$) \\
Secondary depth $d_2$     & 56.3\% & 66.4\% & $+10.1$ ($+6.4$ to $+13.9$) \\
Depth ratio $d_2/d_1$     & 66.9\% & 73.0\% & $+6.1$ ($+3.3$ to $+8.9$) \\
Primary width $w_1$       & 99.2\% & 98.2\% & $-1.0$ ($-2.1$ to $+0.1$) \\
Width ratio $w_2/w_1$     & 94.2\% & 95.6\% & $+1.4$ ($-0.3$ to $+3.1$) \\
Secondary phase $\phi_2$  & 96.7\% & 99.4\% & $+2.8$ ($+1.5$ to $+4.2$) \\
\hline
\end{tabular}
\end{table}

Table~\ref{tab:pixprsa} compares the polyfit and per-pixel fits with the 2\,minute catalog of \citet{Prsa2022}. The polyfit depths agree only to about 10\% and are most often shallower than the 2\,minute depths because of the neighbors' light in our aperture. The pixel fit agrees more often in the depths, also where it comes out shallower than the aperture, and in the secondary phase. The aperture shows the full depth of targets brighter than $T=11$, but only 73\% of it at
$T=13$--14 and 58\% at $T=14$--15 among the target-favored objects (medians, Figure~\ref{fig:dilution}), as dilution predicts. Few 2\,minute targets are this faint, so at the faint end the correction rests on the PRF and the Gaia DR3 neighbors. The aperture depths of faint targets are too shallow, and studies of depths should use the pixel-fit depths, which the catalog gives for nearly all target-favored objects.

\subsection{Heuristic error estimates} \label{sec:errcal}

Each fit gives formal errors from its covariance matrix, enlarged where the fit is poor and where the noise is correlated.
These errors are still underestimated, and a better covariance matrix would not fix them, because a fit can end in another solution when the data change slightly, as happens where the secondary is weak. To learn by how much, we injected about 44,000 PHOEBE binaries \citep{Prsa2016,Conroy2020} into quiet real light curves and fitted them with the catalog code. The binaries match the catalog in period, eclipse width and depth, and signal-to-noise ratio. Half of the injections set the factors and half test them, and since no single factor corrects both the $1\sigma$ and the $2\sigma$ (95\%) errors, we give one for each, per parameter and signal-to-noise band. The factors are largest at the $2\sigma$ level and at low signal-to-noise ratio. The catalog gives these errors where the injections
establish a factor (for 93\% of the target-favored values of $e\cos\omega$ and 29\% of the pixel depths) and the formal error elsewhere. These do not cover $|e\cos\omega|>0.4$, spots or pulsation.

\section{The Catalog} \label{sec:catalog}

\label{sec:structure} \label{sec:tiers} \label{app:columns}

The catalog will be released as one machine-readable table, with one row per plausible unique object (\Nplausible) and one
flagged row per object with a period above 13\,days (\Nlong), \Ncensus\ rows in all. Each row gives the ephemeris, the
eclipse parameters from the light curve and from the pixels, morphology, labels, blend probability,
the most likely other star, and the object's family with the confidence of its host (Table~\ref{tab:columns}). The
rejected objects with the reason for each, the members of every family, the light curves and the pixel products will be
released as a MAST High-Level Science Product. We will also host an interactive website, \url{https://ffi.tessEBs.villanova.edu}, where users can access the data products.

\begin{table*}[t]
\caption{Columns of the catalog table, with the names used in the release. \label{tab:columns}}
\small
\begin{tabular}{lll}
\hline\hline
Group & \parbox[t]{5.0cm}{\raggedright Column} & \parbox[t]{8.6cm}{\raggedright Meaning} \\[1pt]
\hline
Identity & \parbox[t]{5.0cm}{\raggedright \texttt{TIC}, \texttt{GaiaDR4}, \texttt{RAdeg}, \texttt{DEdeg}, \texttt{Tmag}} & \parbox[t]{8.6cm}{\raggedright TIC 8.2 identifier of the named star, its Gaia DR4 identifier, position (J2000, epoch 2016.0) and $T$} \\[1pt]
Sample & \parbox[t]{5.0cm}{\raggedright \texttt{Plaus}, \texttt{LongP}} & \parbox[t]{8.6cm}{\raggedright in the plausible set, and a period above 13\,days (a flagged row, outside every count of this paper)} \\[1pt]
Ephemeris & \parbox[t]{5.0cm}{\raggedright \texttt{Per}, \texttt{e\_Per}, \texttt{r\_Per}, \texttt{BJD0}, \texttt{e\_BJD0}, \texttt{r\_BJD0}} & \parbox[t]{8.6cm}{\raggedright adopted period (days) and epoch of primary (deeper) minimum (BTJD), with their errors and methods} \\[1pt]
Localization & \parbox[t]{5.0cm}{\raggedright \texttt{pBlend}, \texttt{EvLevel}} & \parbox[t]{8.6cm}{\raggedright Equation~(\ref{eq:pblend}) and the evidence behind it} \\[1pt]
 & \parbox[t]{5.0cm}{\raggedright \texttt{SrcTIC}, \texttt{SrcDR3}, \texttt{SrcSep}} & \parbox[t]{8.6cm}{\raggedright the most likely other star, as TIC and Gaia DR3 identifiers, and its distance from the target (arcsec)} \\[1pt]
 & \parbox[t]{5.0cm}{\raggedright \texttt{WeakC}} & \parbox[t]{8.6cm}{\raggedright a weak centroid toward a neighbor overruled by the eclipse map, where $p_{\rm blend}$ is likely too low} \\[1pt]
Family & \parbox[t]{5.0cm}{\raggedright \texttt{FamID}, \texttt{FamN}, \texttt{HostConf}} & \parbox[t]{8.6cm}{\raggedright the object's family, its number of members (1 for a solitary object), and the confidence of the host election, solitary, resolved, probable or unresolved (Section~\ref{sec:families})} \\[1pt]
Geometry & \parbox[t]{5.0cm}{\raggedright \texttt{Dp-pf}, \texttt{Ds-pf}, \texttt{Wp-pf}, \texttt{Ws-pf}, \texttt{Phis-pf}} & \parbox[t]{8.6cm}{\raggedright polyfit depths, widths (phase) and secondary phase} \\[1pt]
 & \parbox[t]{5.0cm}{\raggedright \texttt{SecSrc}, \texttt{SecPhi}, \texttt{SecD}, \texttt{SecRatio}} & \parbox[t]{8.6cm}{\raggedright source, phase, depth and depth ratio of the adopted secondary} \\[1pt]
 & \parbox[t]{5.0cm}{\raggedright \texttt{ecosw}, \texttt{e\_ecosw}, \texttt{EccClass}} & \parbox[t]{8.6cm}{\raggedright $e\cos\omega$, its formal error, and eccentric or circular, unreliable below an eclipse signal-to-noise ratio of 30} \\[1pt]
 & \parbox[t]{5.0cm}{\raggedright \texttt{ce\_ecosw}, \texttt{h95\_ecosw}, \texttt{ce\_pxDp}, \texttt{h95\_pxDp}} & \parbox[t]{8.6cm}{\raggedright calibrated $1\sigma$ error and 95\% half-width of $e\cos\omega$ and of the pixel-fit primary depth, where the injections establish a factor (Section~\ref{sec:errcal})} \\[1pt]
 & \parbox[t]{5.0cm}{\raggedright \texttt{incl}, \texttt{rsum}, \texttt{k}, \texttt{kDeg}} & \parbox[t]{8.6cm}{\raggedright model values, released as a guide, and whether the fit can tell $k$ from $1/k$} \\[1pt]
 & \parbox[t]{5.0cm}{\raggedright \texttt{pxDp}, \texttt{e\_pxDp}, \texttt{pxDs}, \texttt{e\_pxDs}} & \parbox[t]{8.6cm}{\raggedright pixel-fit depths of the two eclipses, undiluted by the neighbors' light, and their errors} \\[1pt]
 & \parbox[t]{5.0cm}{\raggedright \texttt{Morph}} & \parbox[t]{8.6cm}{\raggedright morphology} \\[1pt]
Classes & \parbox[t]{5.0cm}{\raggedright \texttt{KnownEB}} & \parbox[t]{8.6cm}{\raggedright cataloged elsewhere as an EB} \\[1pt]
Flags & \parbox[t]{5.0cm}{\raggedright \texttt{Puls}, \texttt{HB}, \texttt{Magn}, \texttt{Refl}, \texttt{Total}} & \parbox[t]{8.6cm}{\raggedright candidate flags of Section~\ref{sec:lctype}} \\[1pt]
 & \parbox[t]{5.0cm}{\raggedright \texttt{TOI}} & \parbox[t]{8.6cm}{\raggedright a TESS Object of Interest with a known or confirmed planet at our period} \\[1pt]
\hline
\end{tabular}
\end{table*}

\subsection{Morphology} \label{sec:morphclass} \label{sec:morph}

\begin{figure*}[t]
\centering
\includegraphics[width=0.92\textwidth]{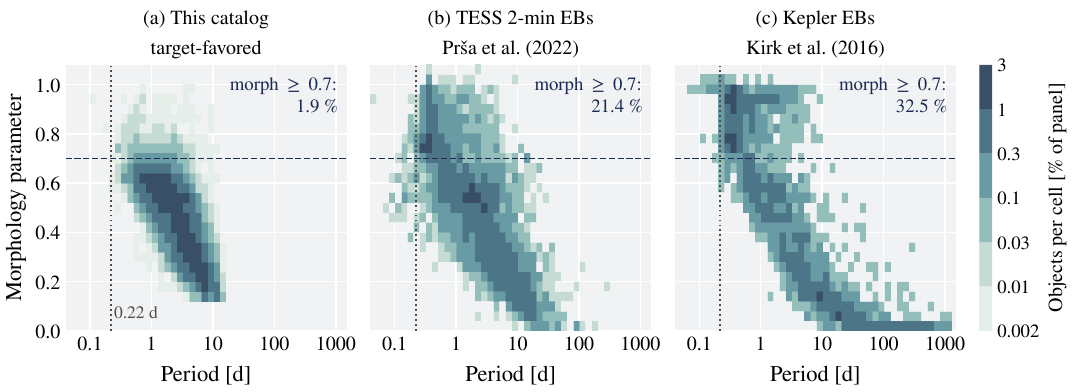}\\[6pt]
\includegraphics[width=0.92\textwidth]{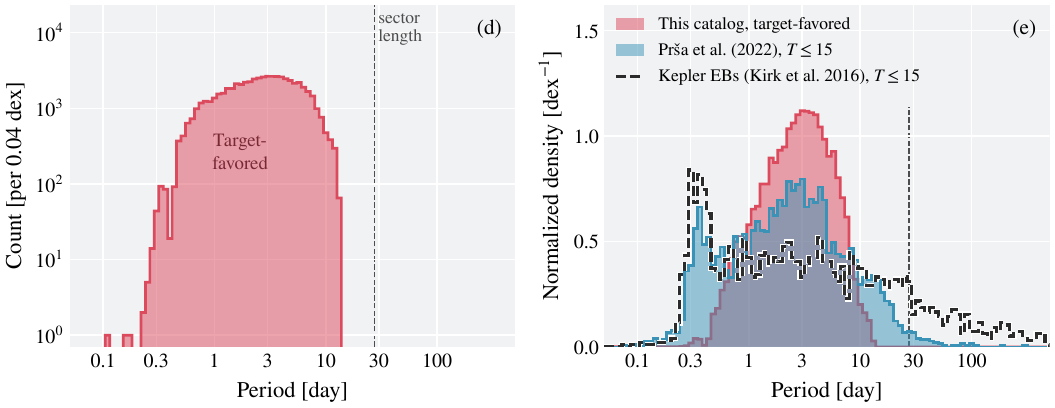}
\caption{Morphology and period. Top, morphology against orbital period for (a) the target-favored catalog objects, (b)
the 2\,minute TESS EBs \citep{Prsa2022} and (c) the Kepler EBs \citep{Kirk2016}, with the share at morphology $\ge0.7$
in each and a dotted line at the short-period limit of contact binaries, about 0.22\,days \citep{Rucinski2007}. Bottom, (d) the period distribution of the target-favored objects, with the sector length marked in both
panels, and (e) the same distribution, normalized and compared with the 2\,minute TESS EBs and the Kepler EBs at $T\le15$.
\label{fig:morph} \label{fig:period}}
\end{figure*}

We place each object on the morphology scale of \citet{Matijevic2012}, as used by \citet{Kirk2016} and
\citet{Prsa2022}, from 0 for well-detached to 1 for ellipsoidal systems. The value is interpolated from the published
values of the reference systems of the 2\,minute and Kepler catalogs whose polyfit shapes are closest to the object's.
An object whose fold is dissimilar to every reference, or that has no usable polyfit, does not have a value assigned,
about 7\% of the target-favored objects. In leave-one-out tests, where each reference system in turn is left out and placed on the
scale by the others, its published value is recovered to about 0.02, and FFI and 2\,minute light curves of the same stars agree to about 0.01. Because the input lists hold few contact binaries, only about 2\% of target-favored objects lie at morphology $\ge0.7$, while about a fifth of the 2\,minute catalog does (Figure~\ref{fig:morph}).

\subsection{Previously cataloged systems} \label{sec:known}

An object is \emph{new} as an EB if it has no EB-class match within 10\arcsec, or by TIC, in any of the 21 EB catalogs we
cross-match (Table~\ref{tab:knowncats}), and if no cataloged member of its family has the same binary's period. On this
definition \NonTargetKnown\ of the target-favored objects were previously cataloged and \NonTargetNew\ are
new, at a stated on-target fidelity of \PurNew\%. The new EBs are cooler and nearer than the known ones and about as bright in $T$, and they have longer periods. Nearly all A and B stars are known, but only about half of the M dwarfs. The known fraction rises toward the Galactic plane, from about 69\% above $40^\circ$ to 85\% within $5^\circ$,
where the OGLE disk fields lie. Blending is also worst near the plane, and the new systems there are the ones most in need of follow-up.

Our period is the same as in the Kepler catalog \citep{Kirk2016} for 98\% of the pairs, never twice the cataloged one and only rarely half of it (Figure~\ref{fig:litperiods}d). With ASAS-SN, ZTF and Kepler together, 96\% of periods agree within
1\% below 6\,days. A quarter disagree by more than 1\% at longer periods, where one
sector holds only two to four cycles. ATLAS and the TESS threshold-crossing events \citep{Twicken2018} list half our period for nearly half
of the shared objects, the expected behavior for near-equal minima. A cataloged period unrelated to ours usually marks a
second signal or another star. About half of the cataloged EBs at an unrelated period are scored neighbor-favored.

\section{Discussion} \label{sec:discussion} \label{sec:quality}

\label{sec:population}

\begin{figure*}[t]
\centering
\includegraphics[width=0.92\textwidth]{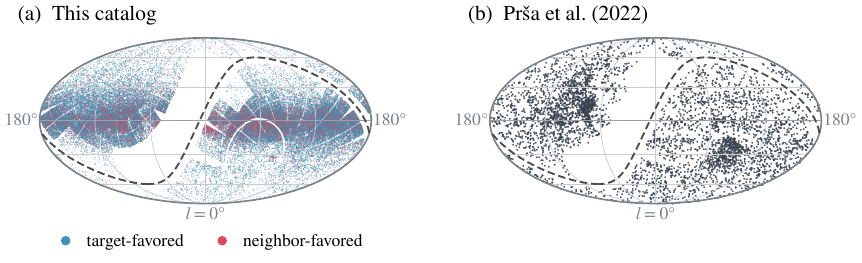}
\caption{(a) The plausible catalog objects on the Galactic sky, with target-favored objects in blue and neighbor-favored
objects in red, drawn in random order so that the color at each place shows the local mix. (b) The
2\,minute TESS EBs of \citet{Prsa2022}. The dashed line is the ecliptic.
\label{fig:skycompare}}
\end{figure*}

In this section we show only the target-favored objects, apart from the sky map (Figure~\ref{fig:skycompare}), which
shows every plausible object. For these objects the properties of the named star can be taken to describe the binary,
and every distribution carries the selections described in Section~\ref{sec:selection}.

\begin{figure*}[t]
\centering
\includegraphics[width=0.85\textwidth]{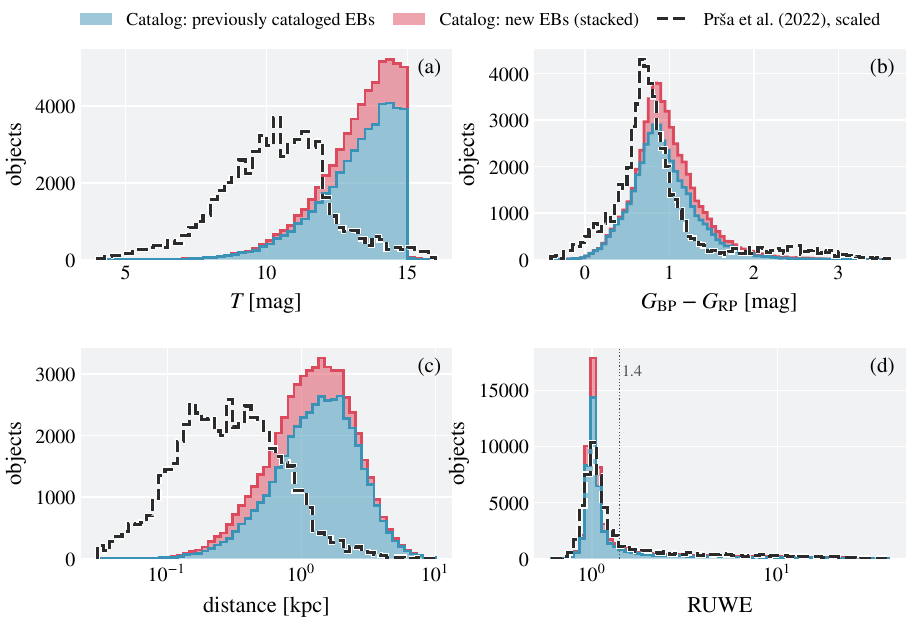}
\caption{Brightness, color, distance and astrometric quality of the target-favored objects, with the previously cataloged and the new ones stacked and the 2\,minute TESS EBs \citep{Prsa2022} dashed and scaled to the same area. (a) $T$. (b) Observed
$G_{\rm BP}-G_{\rm RP}$. (c) Distance, where the parallax signal-to-noise ratio is at least 5. (d) RUWE, with 1.4
marked. \label{fig:properties}}
\end{figure*}

The periods peak near 3\,days (Figure~\ref{fig:period}), and periods shorter than half a day are rare, making up 1.2\% of the catalog but 15.5\% of the 2\,minute EBs of \citet{Prsa2022} at $T\le15$. The catalog is also fainter, redder and more distant than the 2\,minute EBs and lies closer to the Galactic plane
(Figure~\ref{fig:properties}). The typical object is about three magnitudes fainter in $T$ and about four times as
distant, and more than half lie within $10^\circ$ of the plane, over twice the share of the 2\,minute EBs. Counting the
neighbor-favored objects too, the share near the plane is higher still (Figure~\ref{fig:skycompare}), since neighbor-favored
objects are most common there. More of the new EBs have a renormalized unit weight
error (RUWE; \citealt{Lindegren2021a}) above 1.4, which commonly marks an unresolved companion or a poor astrometric solution. Overall 22\% of
catalog objects have RUWE above 1.4, compared with 28\% of the 2\,minute EBs.

\begin{figure*}[t]
\centering
\includegraphics[width=0.8\textwidth]{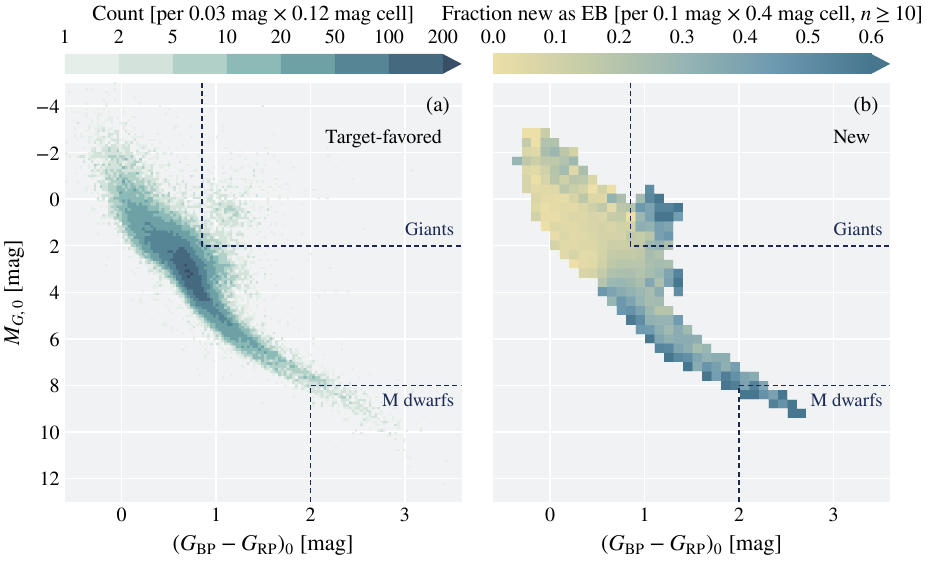}\\[6pt]
\includegraphics[width=0.58\textwidth]{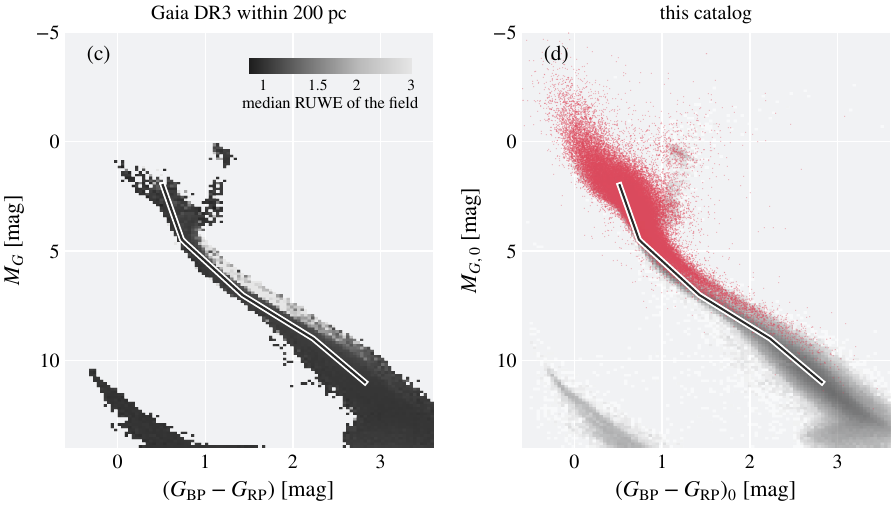}\hfill
\includegraphics[width=0.38\textwidth]{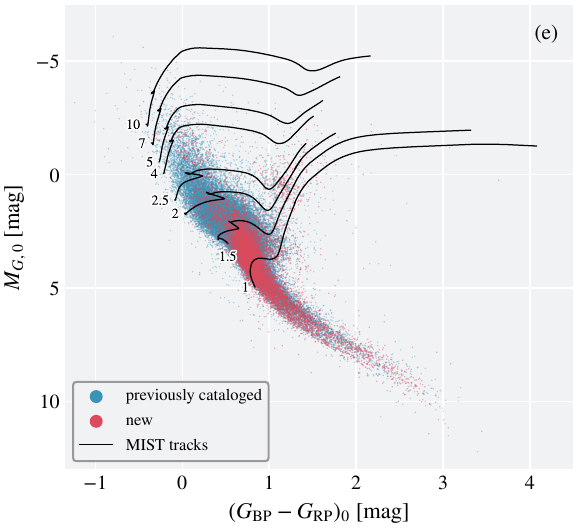}
\caption{Color--magnitude diagrams of the target-favored objects with a parallax signal-to-noise ratio of at least 5.
Top, dereddened with 3-D dust maps \citep{Green2019,Vergely2022}, (a) the number of objects and (b) the fraction that are
new, with the giant and M-dwarf regions dashed. Bottom left, after Figure~19 of \citet{Prsa2022}, (c) Gaia DR3 stars
within 200\,pc shaded by median RUWE and (d) our objects over the field density, with the main-sequence ridge in both.
(e) The objects of (d), cataloged and new, with MIST tracks at [Fe/H]$=0$ labeled by initial
mass in $M_\odot$. \label{fig:cmd} \label{fig:cmdfield} \label{fig:cmdstates}}
\end{figure*}

Figure~\ref{fig:cmd} shows the color--magnitude diagram of the objects with a parallax signal-to-noise ratio of at least 5,
dereddened with 3-D dust maps \citep{Green2019,Vergely2022}. As \citet{Prsa2022} found for the 2\,minute EBs, the catalog
sits above the single-star main sequence of the solar neighborhood, because the combined light of two stars is brighter at
a given color. Of our objects, 91\% lie above the density ridge of the field sequence, whereas only 51\% of the field stars do. Selection
adds to this offset, since at a given distance a brighter system shows its eclipses at a higher signal-to-noise ratio. The elevated RUWE that \citet{Prsa2022} found does not appear relative to the field. Only about a third of our objects, at every distance, exceed the median RUWE of field stars at the same position in
the diagram.
MIST evolutionary tracks \citep{Dotter2016,Choi2016} show that the brightest part holds early-type main-sequence binaries of
several solar masses as well as giants.

\subsection{Completeness and selection effects} \label{sec:completeness} \label{sec:selection}

\begin{figure*}[t]
\centering
\includegraphics[width=\textwidth]{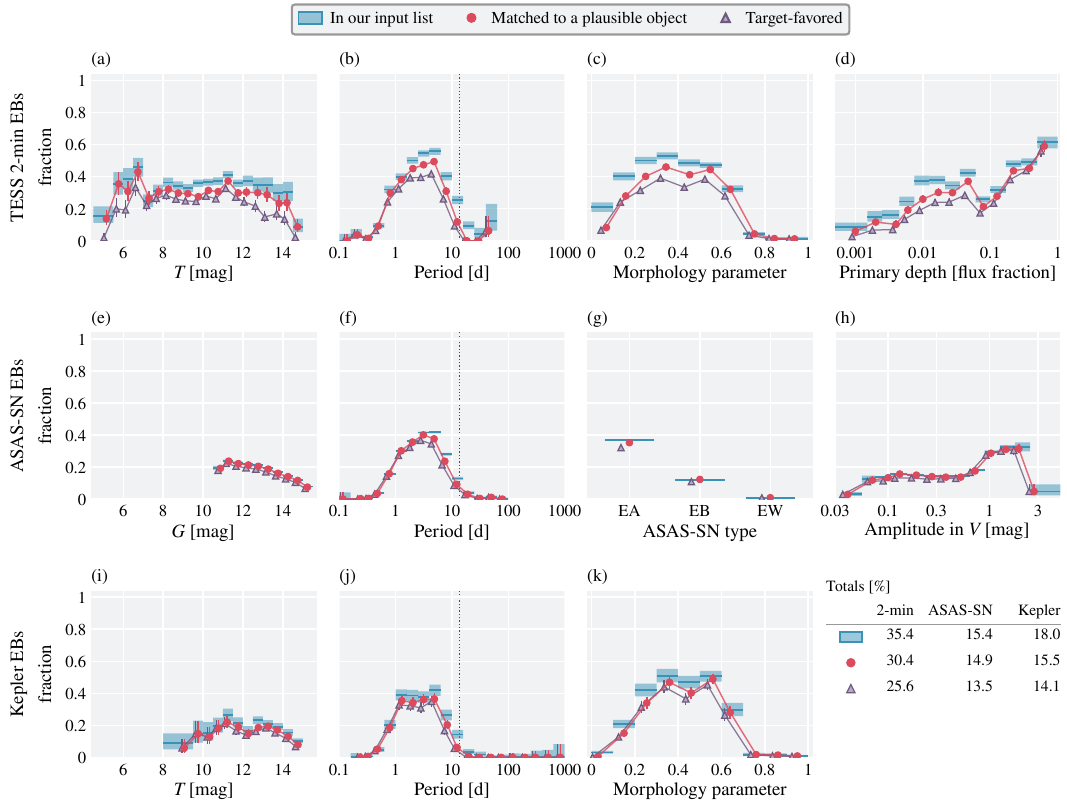}
\caption{Completeness against the 2\,minute TESS EBs \citep{Prsa2022} (a--d), the ASAS-SN EBs (e--h) and the Kepler EBs
\citep{Kirk2016} (i--k). Each row is one reference sample, and its panels bin the sample's EBs by brightness ($T$, or $G$ for ASAS-SN), period,
morphology or type, and depth or amplitude. In each bin the bands give the share of these EBs that is in our input list,
the circles the share matched to a plausible object and the triangles the share that is itself a target-favored object. The dotted line marks one TESS orbit, 13.7\,days. The table gives
the shares over all bins. A reference EB outside our input can still be matched through a neighbor that shows its
eclipse, so the vetting keeps fewer of the EBs in our input (84--91\%) than the ratio of the first two rows suggests.
\label{fig:completeness}}
\end{figure*}

We compare the catalog with three EB samples that do not depend on our input, the 2\,minute TESS EBs \citep{Prsa2022},
the ASAS-SN EA, EB and EW variables \citep{Jayasinghe2018,Jayasinghe2019a,Jayasinghe2019b,Jayasinghe2020,Jayasinghe2021}
and the Kepler EBs \citep{Kirk2016}, each cut to $T\le15$. A reference EB is recovered if it is a plausible catalog object,
or if a catalog object within one TESS pixel has its period at $P$, $2P$ or $P/2$. Of the 2\,minute EBs, \PrsaInInput\%
are in our input and \PrsaRecovered\% are recovered. The shares are lower for the ASAS-SN and Kepler EBs
(Figure~\ref{fig:completeness}). Most reference EBs are lost before our vetting, since only 15--35\% of them are in our input
lists at all, while the vetting keeps 84--91\% of those. The input is not flux-limited, since a similar share of the
2\,minute EBs enters at every magnitude, but it nearly excludes contact binaries. No injection passes through the search
that built the input lists, so we quote no occurrence rates.

The design of the search adds further selections. The sky footprint is that of Sectors~1--26, and single sectors confine the periods below about 13\,days (Section~\ref{sec:longp}).

\subsection{Comparison with other catalogs} \label{sec:disc_compare} \label{sec:disc_loc}

The FFI catalog of \citet{Kostov2025} localized each eclipse with a difference-image photocenter test. Nearly all of their EBs are in our input, and the two
localizations agree where we measure a centroid. Our probability adds a graded value to this test,
and where the eclipse most likely comes from a neighbor it also identifies which neighbor. The catalog of \citet{Prsa2022} is smaller and reaches only brighter
stars, and serves here as the reference for eclipse parameters and epochs. The OBAF candidates of
\citet{IJspeert2021,IJspeert2024} overlap our hot systems, and the spectroscopic orbits of Gaia DR3
\citep{2023A&A...674A..34G} were our best source of alias-free periods. Where both this catalog and the ASAS-SN
value-added catalog \citep{Rowan2022} find $|e\cos\omega|\ge0.05$, the two values typically agree to about 0.004.

\section{Value-Added Products} \label{sec:valueadded} \label{sec:vasubset}

For the target-favored objects, we measure the orbital eccentricities, which show how tides circularize the orbits, identify total eclipses, and flag variability beyond the eclipses, such as pulsation and spots. All three rely on the eclipse fits at the adopted period (Section~\ref{sec:fitting}).

\subsection{Tidal circularization} \label{sec:modeled}

\begin{figure*}[t]
\centering
\includegraphics[width=\textwidth]{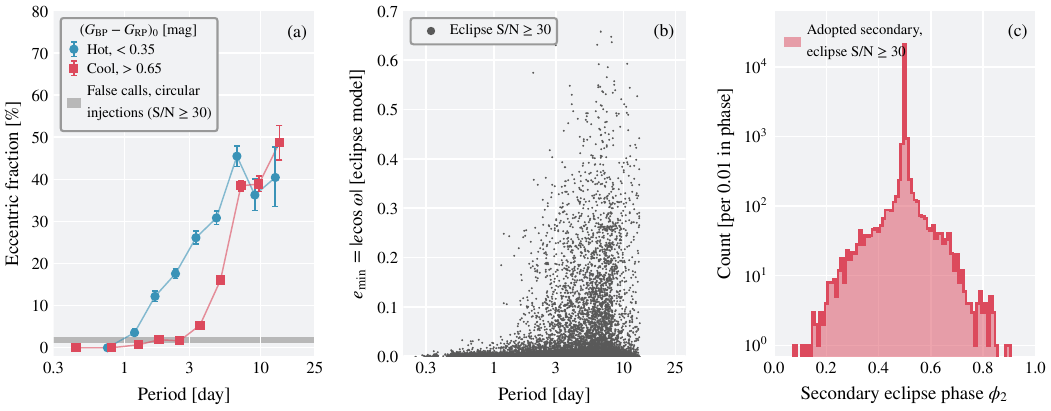}
\caption{Eccentricity. (a) The share of clean, target-favored systems classified as eccentric against period, for hot and cool
systems, with $1\sigma$ errors. The gray band is the false-call rate from circular injections.
(b) The lower limit on the eccentricity, $|e\cos\omega|$, against period for the systems of (a) at a
signal-to-noise ratio $\ge30$. (c) The phase of the adopted secondary eclipse for the same systems.
\label{fig:tides}}
\end{figure*}

We compare hot systems with $(BP-RP)_0<0.35$ and cool ones with $(BP-RP)_0>0.65$ among the target-favored objects with a
clean Gaia solution (parallax signal-to-noise ratio of at least 10, RUWE below 1.4 and 3-D dust) and an eclipse signal-to-noise ratio of at least 30, where the eccentricity class is reliable. At 2--4\,days about a fifth of the hot systems are eccentric but only about 3\% of the cool ones. Above 6\,days the two shares are comparable, at between a third and a half (Figure~\ref{fig:tides}). The contrast survives if we drop the signal-to-noise cut, use a common detectability threshold, or keep only systems at low extinction. This temperature dependence is expected, because tides circularize an orbit much more slowly in stars with
radiative envelopes than in those with convective ones \citep{Zahn1977,Zahn1989}, and it was also seen in Kepler and
earlier TESS samples \citep{VanEylen2016,Justesen2021}.

\subsection{Candidate flags} \label{sec:lctypeva} \label{sec:lctype} \label{sec:totals}

Four candidate flags mark physical effects beyond the eclipses, and a fifth marks total eclipses. Each is defined by the effect itself and is checked against systems in the literature known to show it.

\begin{description}
\item[Pulsating] The pulsating label marks a significant high-frequency peak above 4\,d$^{-1}$ that is confirmed in other sectors and found in a star hot enough to lie inside the instability strip \citep{Murphy2019}. The peak is sought after the folded binary signal is
subtracted and with the orbital harmonics masked. We use 4\,d$^{-1}$ because
slower peaks are mostly spots, rotation or leftover orbital signal, while $\delta$~Scuti and $\beta$~Cephei pulsations
lie above it. Slower pulsators, such as $\gamma$~Doradus stars, are therefore not flagged. We locate each pulsation in the pixels with the
frequency fit of the eclipse map, run at the pulsation frequency, and remove the label where it lies on a neighbor.
Where the pixels are too weak to decide, we kept the label only where the pulsation is evident by eye, and we marked these objects as eye-reviewed. In all, 409 target-favored objects
carry the label.

\item[Heartbeat] An eccentric ellipsoidal variable (heartbeat star) brightens near periastron, where the tidal distortion of the stars
peaks \citep{Kumar1995,Thompson2012,Hambleton2016}. Of the 206 eccentric orbits that show a significant brightening close to periastron and lie inside the color--magnitude envelope of known heartbeat stars, 39 pass a blind eye review with eccentric
controls mixed in, and we flag these 39 as candidates.

\item[Magnetically active] Starspots need a convective envelope and evolve over days to weeks, while ellipsoidal deformation and irradiation
effects do not. The magnetically active candidates therefore show a change in the shape of the out-of-eclipse light
between the two halves of a sector and carry an independent activity type (RS~CVn, BY~Dra or rotational) in VSX, GCVS or
SIMBAD. On stars hotter than about F5 \citep{Kraft1967,Pecaut2013}, which serve as a null set, the
change appears in about 3\%. Among the target-favored objects cooler than about G1, about a fifth
show it, and 402 of these also carry an activity type. From the rate in the hot stars, more than 90\% of these changes are
real, though a change alone does not prove spots. The test requires at
least four orbits in a sector, so it does not reach periods above about 6.5\,days.

\item[High reflection effect binaries] In a close binary each star heats the facing side of its companion, so the out-of-eclipse light gains a negative
$\cos2\pi\phi$ term \citep{Wilson1990}. For 105 systems this hump is significant and no larger than heating can produce
under the most generous physical assumptions, and we publish them as reflection-effect candidates. Light from the wings of a deep eclipse that escapes the eclipse
masks would mimic the hump, so they need confirmation.

\item[Total eclipses] Systems with total eclipses pin the radius ratio and the inclination and are the best candidates for modeling. To identify total eclipses, we fit each eclipse with a trapezoid whose flat-bottom fraction is free. We call an eclipse total when this fraction is well above zero given its error and the bottom shows no curvature. In tests with injected eclipses, this recovers 44\% of the total eclipses and mislabels 4\% of the partial ones as total. We also require the toy model (Section~\ref{sec:polyfit}) to place the
system in inner contact, $\cos i<(r_1+r_2)\,|1-k|/(1+k)$, so that at mid-eclipse the smaller star lies fully
within the disk of the larger. The condition is the same for $k$ and $1/k$, so it holds whichever star the fit takes to
be the larger. Among the target-favored objects with an eclipse at a
signal-to-noise ratio of at least 100, 226 have a flat eclipse in inner contact, and we publish the 221 whose flat bottom
is clear by eye as totally eclipsing candidates. The list is not complete, because the model places several more objects
in inner contact at signal-to-noise ratios too low for the light curve to confirm.
\end{description}

\subsection{A gallery of system types} \label{sec:showcase}

Following Figure~2 of \citet{Prsa2022}, Figure~\ref{fig:showcase} shows one object per row, each picked as a
clean example of its kind. The pulsation in row (g) moves the image centroid as the eclipses do, so it belongs to the
eclipsing system, or to a star too close to it for the centroid to separate, and not to the nearby neighbor. The flares in row (f) were
not localized and could come from a neighbor inside the aperture. Row (h) is TIC~284482112 (CzeV1731), a doubly eclipsing, bound 2+2 quadruple \citep{Zasche2020}. Row (i), TIC~168789840, is the sextuply eclipsing sextuple of
\citet{Powell2021}, target-favored in our catalog at the period of its 1.57\,day binary.

\begin{figure*}[p]
\centering
\includegraphics[width=5.7in]{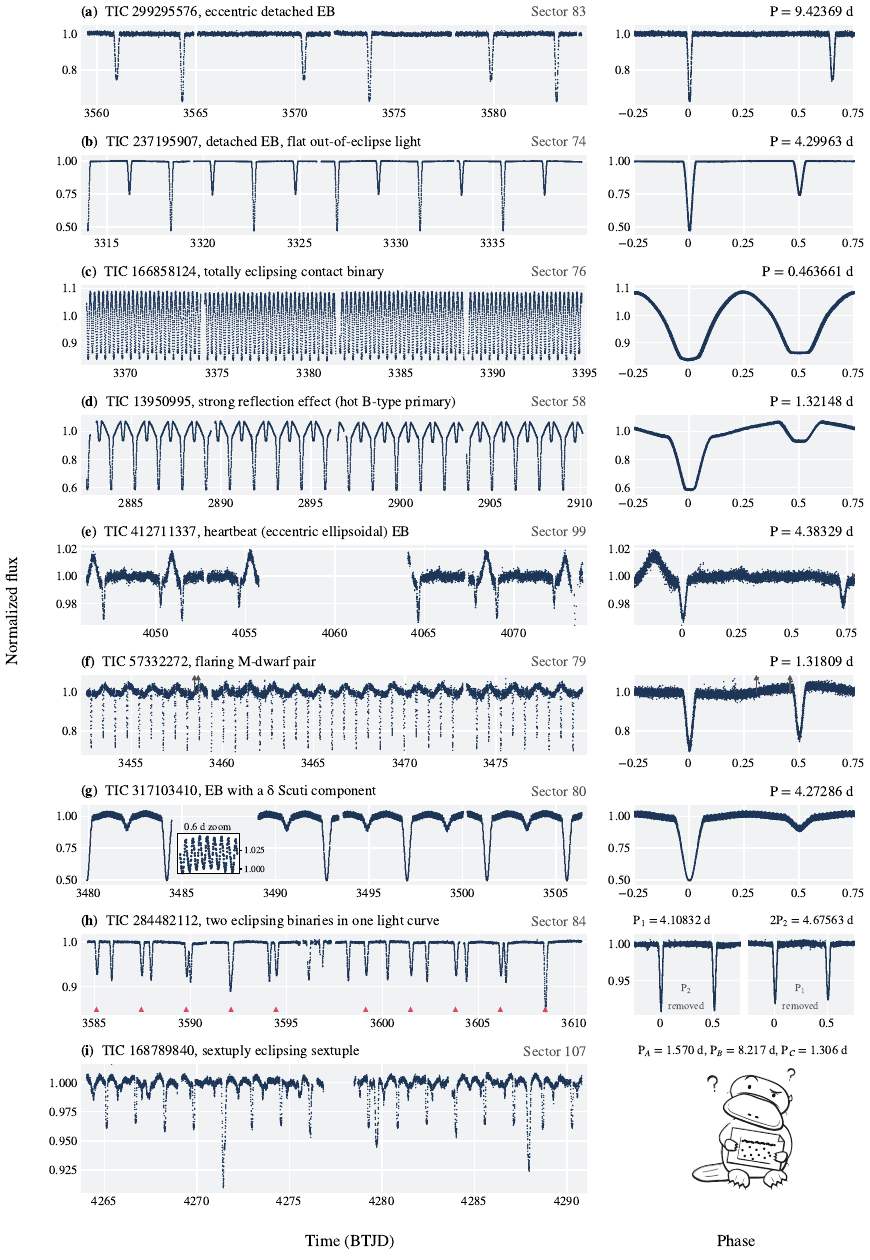}%
\caption{A gallery of system types, after Figure~2 of \citet{Prsa2022}. Each row is one object, with one 200\,s sector on
the left and the same data folded on the period given on the right, with the primary eclipse at phase 0.
\label{fig:showcase}}
\end{figure*}

\section{Conclusions} \label{sec:conclusions} \label{sec:summary}

We have presented a catalog of eclipsing binaries found in the full-frame images of TESS Sectors 1--26. From
nearly 170,000 input light curves we assembled $\sim$ 88,000 plausible eclipsing binaries with periods up to 13\,days. During the process of determining the ephemerides, we inspected the light curves by eye throughout the vetting and the period review, and checked the periods against data from additional sectors.

Since the large FFI pixels mix the light of neighboring stars, we estimate for each object the probability that the
eclipse is on the named star. It combines the difference-image centroid and the eclipse map, and is validated on catalog labels, on simulated blends and, for
the centroid, on eclipses injected into real pixels. On real binaries we reliably tell the target from a neighbor about 6\arcsec\ or more away,
and a companion that Gaia does not list, such as one closer than about 1\arcsec, cannot be
separated at all. Of the plausible objects, about 59,000 are target-favored at a stated fidelity of \PurOnTarget\%, and the more than 12,000 of them that are new as EBs have a stated fidelity of \PurNew\%.

Each object carries eclipse parameters from its light curve and from the pixels, with heuristic errors calibrated on
injected binaries, a morphology score and candidate flags. The eccentricities show that hot binaries stay eccentric to
shorter periods than cool ones, as expected for tidal circularization in radiative envelopes. Catalog completeness is limited by
the input list, since only 15--35\% of reference EBs enter it while the vetting keeps 84--91\% of those that do. Physical solutions for these systems and further extensive analyses are in the works \citep{wrona2027}. A search
beyond the Sectors 1--26 footprint, as well as one designed also for contact binaries, is also planned. 

\section*{Data Availability}
The catalog will be available as a machine-readable table upon publication of this paper, along with the rejected objects, the family members,
the light curves and the pixel products as a MAST High-Level Science Product, \dataset[doi:10.17909/0cp4-2j79]{https://doi.org/10.17909/0cp4-2j79}. The catalog products will also be made available at \url{https://tessEBs.villanova.edu} or 
\url{https://ffi.tessEBs.villanova.edu}.

\begin{acknowledgments}
This work was supported by NASA under grant 23-ADAP23-68. T.P. acknowledges support from the Mendel Postdoctoral Fellowship at Villanova University. This paper includes data collected by the TESS mission, which are publicly available from the Mikulski Archive for Space
Telescopes (MAST). Funding for the TESS mission is provided by NASA's Science Mission Directorate. This work has made use of
data from the European Space Agency (ESA) mission Gaia, processed by the Gaia Data Processing and Analysis Consortium
(DPAC). Funding for the DPAC has been provided by national institutions, in particular the institutions participating in the
Gaia Multilateral Agreement. This research has made use of the VizieR catalogue access tool and the cross-match service
provided by CDS, Strasbourg, France \citep{Ochsenbein2000,Boch2012}, of the SIMBAD database \citep{Wenger2000}, and of the
International Variable Star Index (VSX) operated by the AAVSO. This work uses light curves of the Zwicky Transient
Facility (ZTF), obtained with the Samuel Oschin 48-inch Telescope at Palomar Observatory and retrieved from the NASA/IPAC
Infrared Science Archive (IRSA), and the published variable-star catalogs of ZTF, ATLAS and ASAS-SN. ZTF is supported by
the National Science Foundation. Computations were run on the \texttt{terra} cluster of the Department of Astrophysics and Planetary
Sciences at Villanova University.
\end{acknowledgments}

\facilities{TESS, Gaia, PO:1.2m (ZTF), IRSA}

\software{astropy \citep{Astropy2013,Astropy2018,Astropy2022}, NumPy \citep{Harris2020}, SciPy \citep{Virtanen2020},
pandas \citep{McKinney2010}, Matplotlib \citep{Hunter2007}, scikit-learn \citep{Pedregosa2011}, astroquery
\citep{Ginsburg2019}, astrocut \citep{Brasseur2019}, tess-point \citep{Burke2020}, eleanor \citep{Feinstein2019},
lightkurve \citep{Lightkurve2018}, dustmaps \citep{Green2018}, PHOEBE \citep{Prsa2016,Conroy2020}, numba \citep{Lam2015},
healpy \citep{Gorski2005,Zonca2019}.}

\clearpage
\bibliography{refs}
\bibliographystyle{aasjournalv7}
\end{document}